\documentclass[a4paper,11pt]{article}
\usepackage{jheppub}

\usepackage{xcolor}
\definecolor{christmasred}{HTML}{990000}
\definecolor{christmasgreen}{HTML}{0B3D2E}
\definecolor{christmasgold}{HTML}{A67C00}

\usepackage{graphicx}
\usepackage{dcolumn}
\usepackage{xcolor}
\usepackage{bm}
\usepackage{hyperref}

\usepackage{physics}
\usepackage{booktabs} 
\usepackage{xcolor}
\usepackage{tikz}
\usetikzlibrary{shapes.geometric}

\definecolor{christmasred}{HTML}{990000}
\definecolor{firgreen}{HTML}{0B3D2E}
\definecolor{antiquegold}{HTML}{A67C00}

\usetikzlibrary{arrows.meta,positioning,calc}
\tikzset{
  pq/.style={circle, draw, thick, minimum size=7mm, inner sep=0pt},
  gauge/.style={rectangle, draw, thick, rounded corners=2pt, minimum width=8mm, minimum height=5mm, inner sep=1pt},
  link/.style={thick},
  qlink/.style={thick, -{Latex[length=2mm]}},
  lab/.style={font=\small},
}

\newcommand{\bauble}[1][christmasred]{%
  \begin{tikzpicture}[x=1ex,y=1ex,baseline=0pt]
    \draw[antiquegold,line width=0.08ex]
      (0,1.45) circle[radius=0.15ex];
    \fill[#1] (0,0.6) circle[radius=0.6ex];
    \fill[antiquegold]
      (-0.2,1.1) rectangle (0.2,1.35);
    \fill[white,opacity=0.5]
      (-0.2,0.8) circle[radius=0.12ex];
  \end{tikzpicture}%
}

\newcommand{\christmastree}[1][firgreen]{%
  \begin{tikzpicture}[x=1ex,y=1ex,baseline=0pt]
    \fill[brown!70!black]
      (-0.12,0) rectangle (0.12,0.4);

    \fill[#1]
      (-0.70,0.28) -- (0,1.10) -- (0.70,0.28) -- cycle;
    \fill[#1]
      (-0.55,0.65) -- (0,1.40) -- (0.55,0.65) -- cycle;
    \fill[#1]
      (-0.40,1.00) -- (0,1.65) -- (0.40,1.00) -- cycle;

    \fill[christmasred]
      (-0.23,0.60) circle[radius=0.07ex]
      ( 0.23,0.90) circle[radius=0.07ex]
      (-0.08,1.24) circle[radius=0.07ex];

    \node[
      star, star points=5, star point ratio=2.2,
      fill=antiquegold, inner sep=0pt,
      minimum size=0.45ex
    ] at (0,1.73) {};
  \end{tikzpicture}%
}

\title{A \textcolor{christmasred}{G}eometrically \textcolor{christmasgold}{I}nduced \textcolor{christmasgreen}{F}lavour \textcolor{christmasred}{T}heory}
\author[\bauble]{Hannah Banks}
\author[\christmastree]{and Matthew McCullough}

\affiliation[\bauble]{Center for Cosmology and Particle Physics, Department of Physics,
New York University, New York, NY 10003, USA}
\affiliation[\christmastree]{Theoretical Physics Department, CERN, 1211 Geneva 23, Switzerland}

\abstract{We present a theory of flavour in which, due to accidental symmetries, the observed hierarchies in fermion masses and mixings emerge  without any hierarchies in the ultraviolet.  The observed qualitative differences between charged and neutral lepton sectors are a prediction of the model, directly following from representation theory and selection rules.  To parameterise non-hierarchical breaking we draw $\mathcal{O}(1)$ symmetry-breaking order parameters from flat distributions. The six charged fermion mass ratios and the CKM mixing parameters all lie within, or very close to, the central 68\% ($\sim 1 \sigma$) quantiles of their predicted distributions.  Qualitative aspects of neutrino mass ratios and PMNS distributions are also well described, though quantitative predictions are not as effective as for charged fermions.  The model predicts a distinctive pattern of dimension-6 flavour violation with the strongest probes of UV flavour breaking coming from precision Kaon physics.}

\begin{document}

\preprint{CERN-TH-2026-344}                             
\maketitle


\section{\label{sec:introduction}Introduction}
Flavour looks anything but random.  Taking ratios of gauge-identical fermion masses, rather than absolute values, we are confronted with an extraordinary pattern of 16 dimensionless parameters.\footnote{In this number we include the CKM and PMNS mixing angles and phases, and two mass ratios each for up and down-type quarks, charged and neutral leptons. We do not count the two Majorana neutrino phases not observable in oscillation data.} It is natural to suspect that such structure results from an underlying organising principle.  In this work we entertain the opposite possibility.  Could a flavour sector that seems so precisely ordered in the IR instead emerge from fundamentally generic random $\mathcal{O}(1)$ flavour symmetry breaking in the UV?

\begin{figure}[t]
\begin{center}
\includegraphics[width=0.6\textwidth]{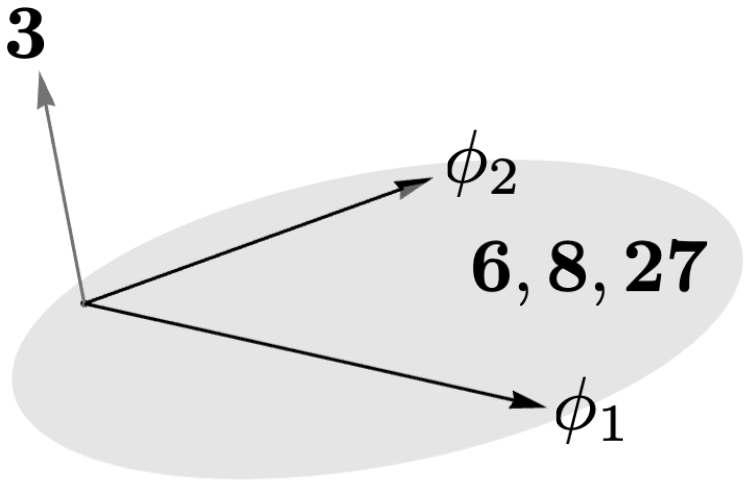} ~ 
\caption{Diagram illustrating the geometric interpretation of the model. We consider two fundamental spurions $\phi_1$, $\phi_2$ subject to independent $\mathcal{Z}_2$ symmetries, which can be considered to span a plane. For ease of presentation we do not distinguish between barred and unbarred irreps.  A $\mathbf{3}$ built from these fundamentals, which is necessary to construct the Yukawa coupling, is orthogonal to the plane to all orders in the spurion expansion and thus respects an accidental $SU(2)$ global symmetry despite complete $SU(3)$-breaking.  At leading order in the spurion expansion a $\mathbf{6}$, as appears in the Weinberg operator, and the flavour violating components of the $\mathbf{8}$ and $\mathbf{27}$, as appear in the dimension-6 SMEFT operators, lie within the plane.  As a result, a large third generation Yukawa is correlated with greater flavour violation in the first two generations.} 
\label{fig:Diagram}
\end{center}
\end{figure}

From a flavour symmetry perspective the charged fermion masses transform as a $\bold{\overline{3}} \times \bold{3}$ under an $SU(3)_F \times SU(3)_{F^c}$.  For simplicity and without loss of generality let us focus on one of these symmetries, $SU(3)_F$.  Historically the hierarchical nature of the charged fermion masses has been interpreted to imply that in the UV there is either a hierarchical pattern of flavour symmetry breaking; $SU(3)_F \to SU(2)_F \to \emptyset$ \cite{BarbieriEtAl1996}, or alternatively a hierarchy of charges in the UV, \`a la Froggatt-Nielsen \cite{FroggattNielsen1979}.\footnote{See also radiative or localisation-based ideas \cite{Weinberg:1972ws,Gherghetta:2000qt,Huber:2000ie}.}

What if there is no fundamental hierarchy and $SU(3)_F$ is instead completely broken all at the same scale?  Na\"ively this hypothesis stumbles at the first hurdle, since all charged fermion masses and mixings would be expected to be comparable.  However, the devil is in the UV assumptions and in effective field theories (EFTs) these assumptions matter.  As we will show, this hypothesis can be consistent with a hierarchical charged fermion mass spectrum if the UV gives rise to accidental symmetries at the renormalisable level \cite{FerrettiKingRomanino2006,Banks:2025pxa,GreljoValenti2026}.  We illustrate this with a simple example.

Consider two spurion fundamental irreps of $SU(3)_F$, denoted here by $\phi_1$ and $\phi_2$, which each also transform under their own $\mathcal{Z}_2$ symmetry, broken only by their vevs.\footnote{Parity symmetries for flavons were also considered in \cite{KnapenRobinson2015}.}  To construct the Yukawa interactions, we wish to determine how they may couple to a $\mathcal{Z}_2$-invariant operator which is also a fundamental irrep of $SU(3)_F$, hereafter $\mathcal{O}_F$.  To do this, an anti-fundamental must be constructed out of $\phi_{1,2}$.  The only way in which to do this is through the cross product
\begin{equation}
\overline{\bold{3}} \sim F_3(\phi_1,\phi_2) \left(a_{12} \phi_1^\dagger \cdot \phi_2 + a_{21} \phi_2^\dagger \cdot \phi_1 \right) \phi_1 \times \phi_2 ~~,\label{eq:basics}
\end{equation}
where the function $F_3(\phi_1,\phi_2)$ is a singlet under all symmetries and the $a_{ij}$ are numerical coefficients.  It is a straightforward exercise to show that no operators not involving the cross product can enter.\footnote{In a different context \cite{KingRoss2001} also explored the role of cross-products in flavour.}

$\mathcal{O}_F$ can thus only couple to a \emph{single} $SU(3)_F$ anti-fundamental, which is the above combination.  Now suppose both $\phi_1$ and $\phi_2$ obtain non-vanishing non-aligned vacuum expectation values (vevs) of a comparable magnitude, thus directly breaking $SU(3)_F \to \emptyset$ at the same scale.  In an IR theory this breaking will permeate through to all operators.  However, $\mathcal{O}_F$ can only experience $SU(3)_F \to SU(2)_F$ breaking, with the $SU(2)_F$ remaining an unbroken accidental symmetry \emph{at all orders}.  This is because the two spurions span a plane and the cross-product contains the single vector direction orthogonal to that plane.  That single vector preserves the $SU(2)_F$.  This is shown schematically in Fig.\ \ref{fig:Diagram}.

More broadly, $\mathcal{O}_F$ experiences a hierarchical pattern of symmetry breaking despite the UV exhibiting no such hierarchy.  That an accidental $SU(2)_F$ symmetry can emerge for the Yukawa operator within such a simple model is remarkable and calls into question the na\"ive expectation that the hierarchies observed in the Yukawas must be linked to some form of hierarchy in the way that flavour symmetries are broken.

Now consider the introduction of a third spurion $\phi_3$.  Were it to be coplanar with the previous two then again the Yukawa operator would only see the direction normal to the plane, preserving the $SU(2)_F$ symmetry.  As a result, the light fermion Yukawas must be proportional in some way to the angle between the $\phi_1 - \phi_2$ plane and the $\phi_3$ direction.  Since this geometric factor is strictly $\leq 1$ this introduces an order parameter for $SU(2)_F$-breaking.  We will ultimately see how this feeds into the quantitative predictions.

Were such a story to be true in the UV, for all flavours of fermion (identifying for instance $F=Q,L$ and $F^c = U, D, E$) what would the generic expectations be?  A striking immediate prediction is that, if Majorana, the neutrino masses and mixings should \emph{not} be very hierarchical, whereas all charged fermion masses and mixings should be.  The explanation is very simple.  The charged fermions enjoy their accidental $SU(2)_F$ whereas the Weinberg operator \cite{Weinberg1979}, being a $\bold{6}$ under $SU(3)_F$, would experience all of the flavour symmetry breaking at once.  This is relatively obvious since there is no cross-product at leading order, thus the Weinberg operator `sees' a symmetry-breaking spurion lying predominantly in the $\phi_1 - \phi_2$ plane, being rank-two already with two spurions, and rank-three with three.  In terms of the spurion irreps one can construct a $\bold{6}$ as
\begin{equation}
\overline{\bold{6}} \sim F_6(\phi_1,\phi_2) \left(b_{1} \phi_1 \phi_1 + b_2 \phi_2 \phi_2 \right)^\dagger + F'_6(\phi_1,\phi_2)  \phi_1^\dagger \phi_2^\dagger + F''_6(\phi_1,\phi_2)  (\phi_1 \times \phi_2) ~ (\phi_1 \times \phi_2)   ~~,\label{eq:Weinberg}
\end{equation}
where $F_6$ and $F''_6$ are singlets under all symmetries and $F'_6$ is odd under the two $\mathcal{Z}_2$ symmetries.  The last two terms are higher-order in the spurion insertions and so are treated as a subdominant contribution to neutrino masses throughout.  The Weinberg operator thus sees all of the $SU(3)_F \to \emptyset$ breaking at the same scale and no strong hierarchies should be present.\footnote{The role of anarchy in neutrino masses has been studied for some time, see e.g. \cite{Hall:1999sn,Haba:2000be}.  The possibility of significant differences between charged and neutral fermions emerging from a common framework was considered in \cite{AlonsoEtAl2013Minimum}.}

A second generic prediction arises for the charged fermions.  Capturing the imprint of the UV physics at low scales through the SMEFT one encounters operators which transform in $\bold{8}$'s and $\bold{27}$'s of the flavour symmetries. For the same reason as the Weinberg operator, these do not benefit from an accidental $SU(2)_F$ symmetry.  As a result, the flavour-breaking in the SMEFT is expected to be non-hierarchical and the largest breaking should be \emph{orthogonal} to the heaviest fermion, again since the latter is sourced by a cross-product.  This is contrary to the phenomenologist's dreams of a low flavour scale, but consistent with the model-builder's task to divine the structure of the UV from the clues left scattered in the IR.

A reader who has made it this far will already ponder how hierarchical masses for the first two generation charged fermions are generated once $\phi_3$ is introduced.  At first pass this would seem to destroy the initial successes of the theory, since there would be no more accidental symmetry and if $|\phi_1|\sim|\phi_2|\sim|\phi_3|$ there would be no hierarchy either.  However, the accidental symmetry again comes to the rescue.

For the sake of explanation, let us assume there is some small hierarchy in the magnitude of the VEVs for these fields,\footnote{There may also be some small hierarchy in the angle between $\phi_3$ and the $\phi_1 - \phi_2$ plane.} such that $|\phi_i|\sim\epsilon^{i-1}$.  We will see that $\epsilon$ need not be particularly small.  Assuming also a similar expansion for the VEVs of $SU(3)_{F^c}$-breaking, one can show that the charged fermion mass eigenvalues will scale as
\begin{equation}
m_F \propto (1, \epsilon^4, \epsilon^8)   ~~,
\end{equation}
thus to achieve the top-up quark mass hierarchy would only require $\epsilon \sim 1/4$ which is not particularly small.  For comparison, drawing three numbers between $0-1$ with a flat distribution the probability that the smallest is a factor $\epsilon^2 \sim 1/16$ smaller than the largest is $P\sim 12\%$.

In this work we will elaborate on the structure already described.  Since basic geometry plays a fundamental role and facilitates a clear understanding of its predictions, we will refer to this scenario as a `Geometrically Induced Flavour Theory' or GIFT for short.   We draw on statistical distributions for the background values of the $\phi$ fields.  This is not to elevate randomness to a pedestal, but instead to explore the implications of a scenario in which the flavour symmetries are all broken generically by $\mathcal{O}(1)$ amounts.  This is similar in spirit to e.g.\ \cite{vonGersdorff2017,AbreuDeSouzaVonGersdorff2020}.  We will show that the `generic' predictions of this ansatz are remarkably successful in matching the observed mass and mixing hierarchies of the charged fermions and reasonably successful for the neutrino sector.  We will see that an inverted mass ordering for the neutrinos is favoured for the prediction of the PMNS parameters and normal ordering for the mass ratios.  Finally, the GIFT framework predicts that new physics in the flavour sector would show up first in the first two generations, most likely in precision kaon physics.

\section{Elaboration}\label{sec:setup} 
As emphasised, the central premise of this work is that the breaking of the flavour symmetries in the deep UV is effectively random.  Not in the sense that randomness is some fundamental property of nature, but in the sense that the parameters which play a role in the dynamics of flavour breaking take values which are neither special nor structured and so, for practical purposes, can be considered $\mathcal{O}(1)$ random numbers.

It is obvious that if the entries of the Yukawas, $Y_F$, were random, essentially assuming that the fundamental flavour breaking occurs directly in the form of a ($\overline{\mathbf 3},\mathbf 3$), then the observed hierarchies in masses and mixings would not be generated.  There must be some further structure.  To this end, we may iterate a little further, supposing that flavour is broken in an analogous way, in that for each flavour group there are three fundamental triplet spurions $\phi^F_{a}$ for $SU(3)_F$ and three triplets $\phi^{F^c}_{a}$ for $SU(3)_{F^c}$, all with random $\mathcal{O}(1)$ magnitudes and random orientations.  This is the minimal option for generating a rank-3 Yukawa if flavour is to be broken by fundamental irreps.

\begin{figure}[t]
\begin{center}
\includegraphics[width=\textwidth]{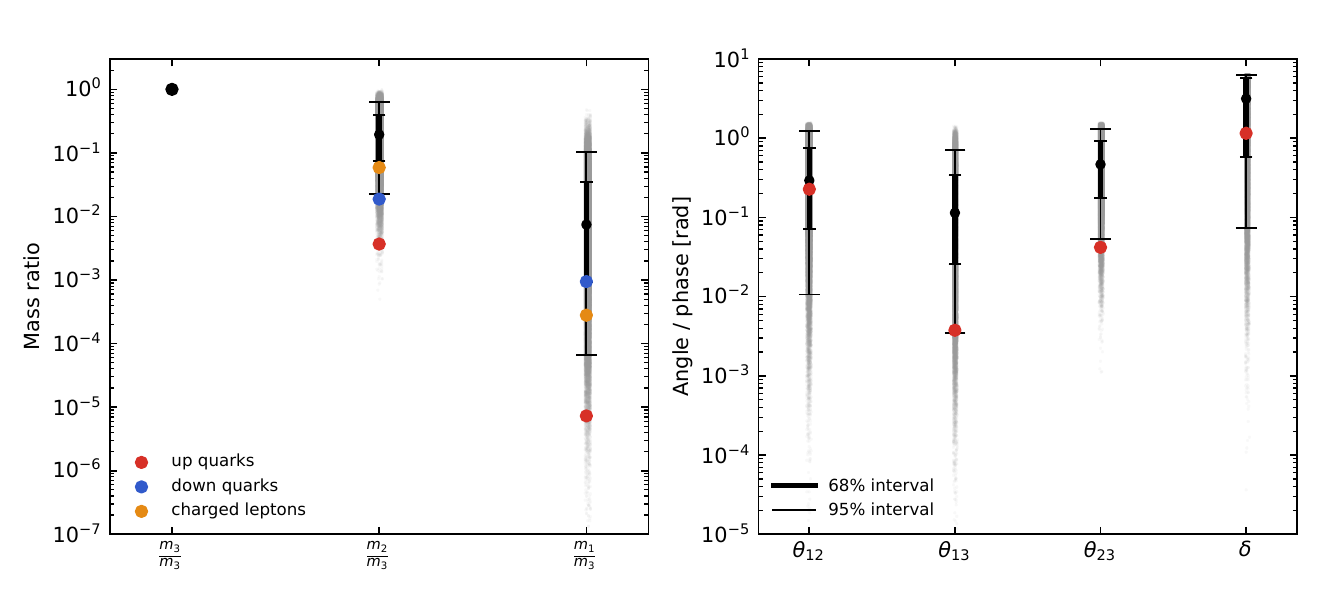} ~ 
\caption{Left:  Ratios of fermion masses generated under the most na\"ive assumption of Eq.~\ref{eq:nohier}.  The gray points show the values generated from a sample of $10^5$ random draws.  The black dots correspond to the median values, the thick (thin) black error bars to the $16\%$ $(2.5\%)$ and $84\%$ ($97.5\%$) sampling intervals, which qualitatively correspond to $\sim 1 \sigma$  ($\sim 2 \sigma$) ranges.  The observed mass ratios in the SM are shown as coloured dots, taken from the PDG-input analysis of \cite{Antusch:2025fpm} evaluated at the Z-mass.  Right: The CKM parameters generated under the same assumptions, with observed values shown in red \cite{PDG2026}.  There is disagreement between predicted and observed values.} 
\label{fig:NoHier}
\end{center}
\end{figure}

The Yukawa is then constructed as
\begin{equation}
Y^F \propto \sum_{a,b=1}^{3} c_{ab} \phi^F_{a} \phi^{F^c}_{b} ~~,
\label{eq:nohier}
\end{equation}
where the $c_{ab}$ are also random $\mathcal{O}(1)$ numbers. Parameterising the spurions and populating them as detailed in App.\ \ref{app:spurpar}, we may calculate the range of hierarchies expected in the Yukawa matrices.  This is plotted in the left panel of Fig.~\ref{fig:NoHier}.  The CKM matrix arises because although the underlying breaking of $\text{SU}(3)_Q$ originates from the same three spurions, they enter into the Yukawa in (randomly) different linear combinations.

Under this hypothesis one expects to generate small hierarchies, arising from the products of randomly small numbers.  However, Fig.~\ref{fig:NoHier} demonstrates that these hierarchies are not sufficient to match those observed, in either masses or mixing angles, with the majority of observables lying outside the preferred $1\sigma$ regions.  The observed hierarchies are thus not typical predictions of this scenario.

The GIFT, as outlined in Sec.\ \ref{sec:introduction}, makes the further assumption that an independent $\mathcal{Z}_2$ selection rule acts on each fundamental spurion. The Yukawa coupling is therefore built, at leading order, from quartic combinations of spurions on each flavour side. For each $a < b$ there exist two such combinations
\begin{align}
    \Phi^F_{ab,+}
    &= \bigl(\phi_a^{F\dagger}\phi_b^F\bigr)
       \bigl(\phi_a^F \times \phi_b^F\bigr),
    \nonumber\\
    \Phi^F_{ab,-}
    &= \bigl(\phi_b^{F\dagger}\phi_a^F\bigr)
       \bigl(\phi_a^F \times \phi_b^F\bigr).
    \label{eq:quartic_covariants}
\end{align}

\begin{figure}[t]
\begin{center}
\includegraphics[width=\textwidth]{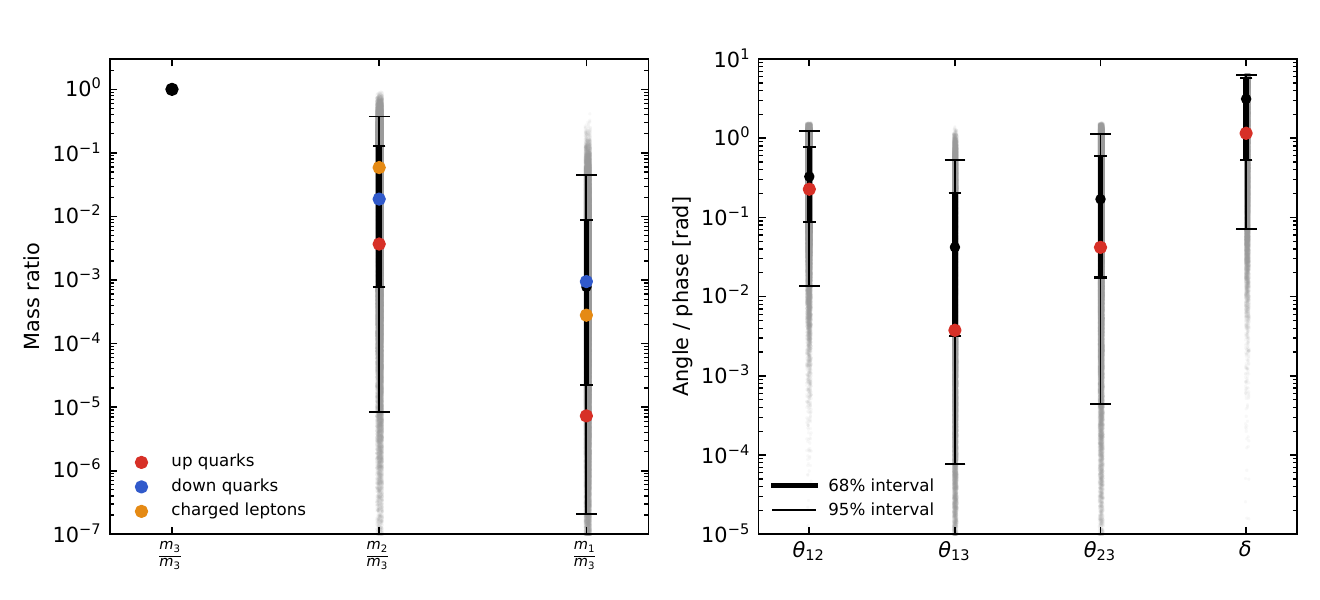} 
\caption{As in Fig.~\ref{fig:NoHier}, however for the $\mathcal{Z}_2$ GIFT of Eqs.~\ref{eq:quartic_covariants} and \ref{eq:Z2_Yukawa}.  All observed parameters fall largely within the ranges predicted by the model.} 
\label{fig:Hier}
\end{center}
\end{figure}

For three fundamental spurions, there are six such constructions per flavour group, labelled by $I=(12,+),(12,-),(13,+),(13,-),(23,+),(23,-)$. The Yukawa is then constructed according to
\begin{equation}
    Y^F \propto
    \sum_{I,J=1}^{6}
    C^F_{IJ}\,\Phi^F_I\,\Phi^{F^c}_J .
    \label{eq:Z2_Yukawa}
\end{equation}
where $C^F$ is a $6 \times 6$ real matrix whose 36 entries are independently drawn from a flat distribution on $[-1,1]$. The up and down type Yukawas share the same $SU(3)_Q$ spurions but have independently sampled coefficient matrices.                                                             Since the Yukawa contains eight field insertions, modest hierarchies amongst the fundamental spurions  can become substantially amplified in the Yukawa. The resulting predictions are shown in Fig.~\ref{fig:Hier}.  Remarkably, all measured observables lie almost within the $\sim 1 \sigma$ range of model predictions.

\begin{figure}[t]
\begin{center}
\includegraphics[width=\textwidth]{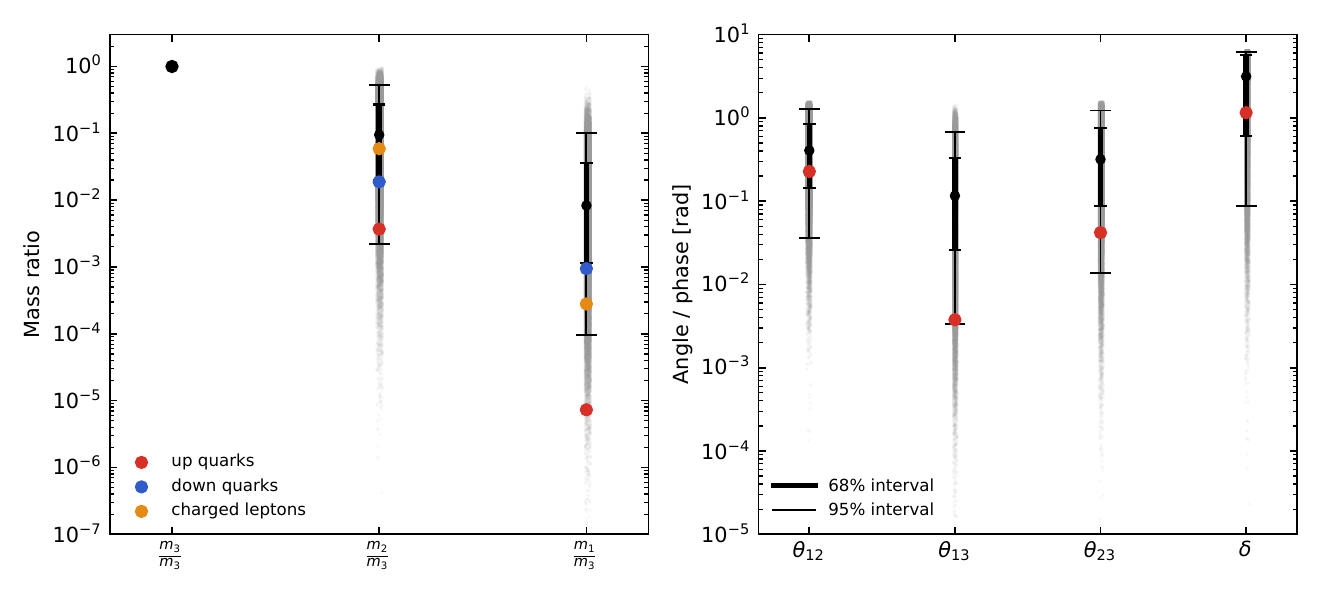} 
\caption{As in Fig.~\ref{fig:NoHier}, however for the $\mathcal{Z}_2$ GIFT of Eqs.~\ref{eq:quartic_covariants} and \ref{eq:Z2_Yukawa} but formed from 4 fundamental spurions in each flavour group, which leads to disagreement with observed values.} 
\label{fig:4spurions}
\end{center}
\end{figure}

If, instead of three, there were four symmetry breaking spurions, the observed values for mass hierarchies and mixing parameters fall predominantly outside of the $1\sigma$ ranges predicted by the model, as shown in Fig.~\ref{fig:4spurions}.  As a result, it is important that only three spurions from each flavour group  participate in the Yukawa.

\subsection{Top Yukawa}\label{sec:top}
The model as presented makes predictions for mass hierarchies and mixing parameters.  However it has nothing to say with regard to the scale of flavour symmetry breaking nor the overall magnitude of Yukawa couplings.  As the Yukawas arise at $\mathcal{O}(\phi^8)$ in terms of the underlying spurions, some comments are in order.

If the Yukawas arise in terms of a convergent perturbative EFT expansion in fields beginning at $\mathcal{O}(\phi^8/\Lambda^8)$ where $\Lambda$ is some other UV scale, then clearly one expects the largest Yukawa coupling to be suppressed if the EFT expansion converges:  To have $\mathcal{O}(\phi^{10}/\Lambda^{10}) \ll \mathcal{O}(\phi^8/\Lambda^8)$ requires $\phi \lesssim \Lambda$.  How, then, could an $\mathcal{O}(1)$ top Yukawa coupling be generated?\footnote{A similar issue was discussed in \cite{FeldmannMannel2008,KaganEtAl2009,Banks:2025pxa}.}

It seems inevitable that the model ought to require the top sector to be strongly coupled or, at least, to contain $\mathcal{O}(1)$ expansion factors which need resumming.  Na\"ively this would call into question the predictivity of the model, however we show here that the qualitative predictions of the model are robust even if the EFT expansion is not perturbatively convergent for the top quark.  We may see this already from Eq.\ \ref{eq:basics}.  The top Yukawa is generated by the two largest spurion values, and so it may be that the expansion in these spurions is not perturbative.  In other words, one cannot calculate the overall coefficient of the Yukawa perturbatively. 

However the two largest spurions preserve a rank-1 Yukawa, hence the generation of the first two generation Yukawas requires the presence of the third spurion.  Importantly, the expansion in terms of combinations involving this spurion can remain convergent despite a large top Yukawa.  As a result, even though we may not have perturbative control over the $\mathcal{O}(1)$ coefficients governing successive terms in the spurion expansion, the mass hierarchy can remain under perturbative control.

\subsection{Neutrino Sector}\label{sec:neutrinos}
Since the Weinberg operator transforms in the $6$ irrep of $\text{SU}(3)_L$, its leading coefficient is constructed  quadratically according to Eq.\ \ref{eq:Weinberg} from the same $SU(3)_L$ spurions that enter the charged-lepton Yukawa.  Mild hierarchies among the fundamental spurions are therefore not amplified to the same extent as in the charged-fermion sector where, in order to build a triplet, they necessarily enter quartically. In this way the model predicts a qualitative difference between the charged and neutral fermion sectors, with strong hierarchies expected in the former but not in the latter.  

\begin{figure}[t]
\begin{center}
\includegraphics[width=\textwidth]{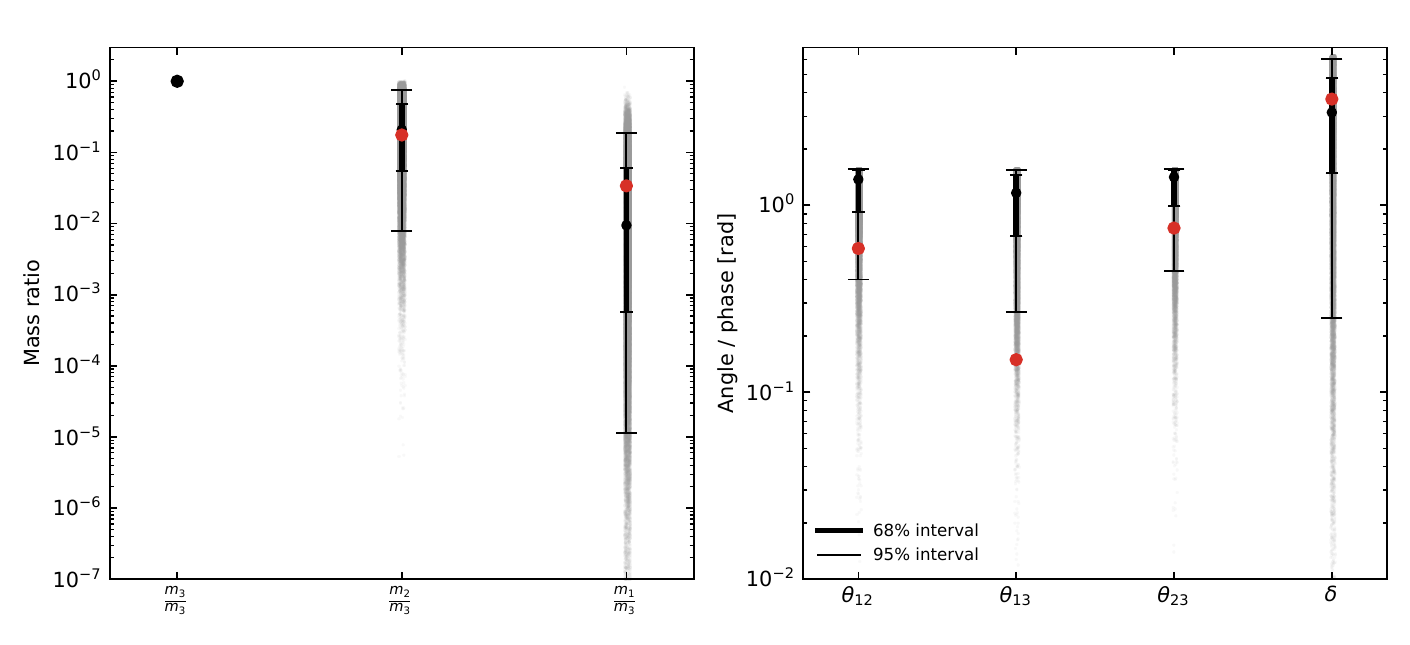} ~ 

\caption{As in Fig.~\ref{fig:NoHier}, however for the $\mathcal{Z}_2$ model of Eq.~\ref{eq:Weinberg} (to leading order in the spurion expansion) as applied to the neutrino sector for the normal mass ordering.  Significant differences between the observed and predicted mixing angles in the PMNS matrix are seen.  For reference the lightest mass, $m_1$, is set to 1.7 meV and for mass ratios and PMNS parameters we use the central values from \cite{Esteban:2024eli} for this value of $m_1$.} 
\label{fig:nunormal}
\end{center}
\end{figure}

\begin{figure}[t]
\begin{center}
\includegraphics[width=\textwidth]{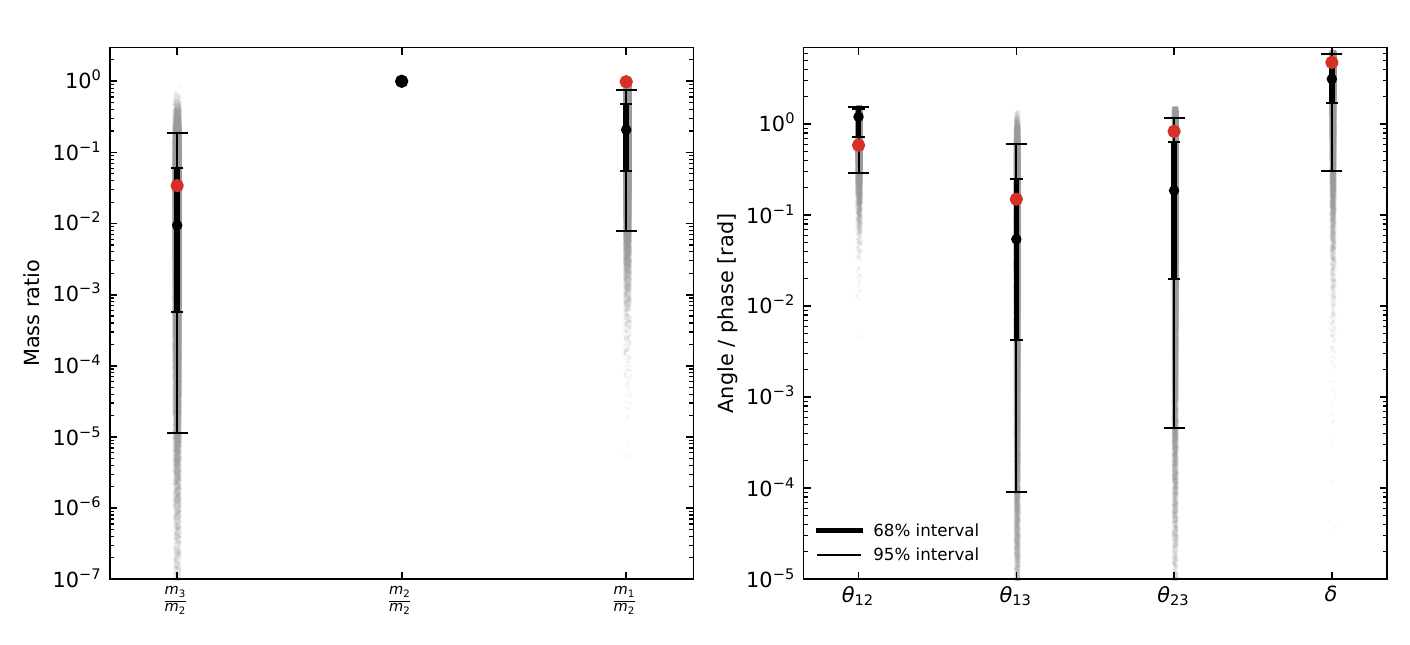} ~ 

\caption{As in Fig.~\ref{fig:nunormal}, however for the inverted mass ordering, demonstrating good agreement between predicted and observed mixing angles. For reference we set the lightest mass, $m_3$, to be 1.7 meV.} 
\label{fig:nuinverted}
\end{center}
\end{figure}

This is demonstrated in Figs.~\ref{fig:nunormal} and ~\ref{fig:nuinverted} where we show distributions of neutrino mass ratios and PMNS parameters under the assumption of normal and inverted ordering respectively. The distributions are constructed from the same underlying set of $10^5$ random spurion draws, setting the lightest neutrino mass to 1.7 meV for demonstrative purposes in both cases and retaining only the leading order term in the spurion expansion of the $\mathbf{6}$. It is evident from the figures that the PMNS distributions predicted by this model show better agreement with inverted mass ordering compared to normal mass ordering. Indeed we see that for the former, all three mixing angles and the CP violating phase fall within the central 95\% intervals of the distributions predicted by the model, whereas for normal ordering, the measured value of $\theta_{13}$ falls in the tails. This can once more be explained with a geometric interpretation.  Consider again the limit where the $L$ spurions which enter both the neutrino and charged-lepton mass matrices (albeit via different contractions) are coplanar.  Furthermore, take only the first term of Eq.\ \ref{eq:Weinberg}, which leads in a perturbative expansion. As discussed previously, the massive charged lepton direction is perpendicular to that plane, whereas these leading quadratic Weinberg coefficients only have support within it.  In other words, the magnitudes of charged and neutral lepton mass matrix elements are anti-correlated. The direction associated with the tau therefore coincides with the massless neutrino eigenstate, whereas the two generically massive neutrino states lie within the plane orthogonal to the tau direction. For normal ordering, the massless state is labelled $\nu_1$ whereas the heaviest state $\nu_3$ lies in the plane. As a result the overlap of  $\nu_3$ with the electron direction is not generically suppressed. For inverted ordering however, $\nu_3$ is instead the massless state, which is aligned with the tau direction. In the limit of coplanar spurions one thus has that 
\begin{equation}
\theta_{13}=\theta_{23}=0.
\end{equation}

Departures from planarity for the Wilson coefficient are possible from the last term of Eq.\ \ref{eq:Weinberg}, which can generate non-zero mass for the lightest neutrino, but no mixing with the heavier neutrinos.  In any case, such effects are suppressed in the spurion expansion and so the leading-order geometry explains the qualitative differences and ordering-dependent hierarchies observed in the numerical distributions. Specifically,  $\theta_{13}$ is expected to be large for normal mass ordering whereas both $\theta_{13}$ and $\theta_{23}$ are suppressed for inverted ordering.

Although the PMNS predictions clearly favour an inverted hierarchy, the neutrino mass ratio predictions show better agreement for the normal hierarchy.  Since it depends on the underlying distribution we do not attempt to quantify a neutrino mass ordering here.

\subsection{Flavour Phenomenology}\label{sec:flavpheno}
We now explore the pattern of flavour violation in dimension 6 four-fermion SMEFT operators predicted by the GIFT. We focus on chirality-preserving quark currents, whose flavour-violating coefficients transform in the $\mathbf{8}$, $\mathbf{27}$, and mixed $(\mathbf{8},\mathbf{8})$ representations of the SM flavour symmetries. Unlike the Yukawas, these constructions do not preserve an accidental SU(2) symmetry in the planar limit and consequently exhibit a very different pattern of flavour violation compared to the Yukawas, and thus many traditional flavour scenarios such as MFV \cite{DAmbrosioEtAl2002}. 

These flavour tensors can be constructed directly from the fundamental spurions as explicitly detailed in Appendix~\ref{app:smeft}. In figure~\ref{fig:smeft} we display distributions of the magnitudes of the flavour changing coefficients associated with the (12), (13) and (23) generation pairs for each representation, evaluated in the physical quark mass basis.  For the $\mathbf{8}$, we display the off-diagonal components $|A_{ij}|$ associated with one flavour changing current, whereas for the $\mathbf{27}$ and $(\mathbf{8},\mathbf{8})$, we display the components $|C_{ijij}|$ which correspond to operators in which  both currents change flavour. The black points and error bars show the median and both the 68\% and 95 \% intervals from $10^5$ randomly drawn configurations. For the $\mathbf{8}$ and $\mathbf{27}$ representations we construct separate tensors for the $SU(3)_Q$, $SU(3)_u$ and $SU(3)_d$ flavour groups. Evaluating the $Q$ currents in both the up and down mass bases yields four distinct quark current combinations: $u_L$, $d_L$, $u_R$ and $d_R$. The mixed $(\mathbf{8},\mathbf{8})$ tensor couples currents from different flavour groups yielding five distinct combinations (once again allowing for the projection of $Q$ into the up and down mass bases):  $(u_L,u_R)$, $(d_L,u_R)$, $(u_L,d_R)$, $(d_L,d_R)$ and $(u_R,d_R)$. Within each representation the distributions for the different quark currents align and we therefore display a single representative line for each. 

From the figure, we observe that transitions between the first two generations are preferred for all three representations. Conversely, transitions involving the third generation are suppressed. The medians of transitions between the (13) and (23) generations are (approximately) coincident in the octet and mixed octet channels, whereas in the $\mathbf{27}$ there is an additional suppression in the (23) direction. 

To understand this pattern it is once again instructive to consider the limit where all three spurions in a given flavour group are coplanar. As discussed previously, this results in a Yukawa which is rank 1 to all orders in the spurion expansion, with the eigenvector associated with the non-zero mass directed perpendicular to the plane. In contrast, the leading octets are formed from the outerproducts of fundamentals with their traces removed. The outerproducts have support within the plane and, being proportional to the identity, the subtracted trace does not introduce any entries connecting the plane and its normal.  It is straightforward to show that the massive Yukawa direction is therefore a simultaneous eigenvector of every leading octet. In a mass basis in which the massive state is labelled $3$, the (13) and (23) components of the octet therefore vanish at leading order whilst the $2\times 2$ light generation block is generically unsuppressed.  Since the two light generations are massless and therefore degenerate in this limit this block can be freely rotated to simultaneously diagonalise the Yukawa and the octet. Although departures from planarity are necessary to  generate masses for the light quarks and, in turn, off-diagonal octet entries involving the third generation, these components will generically be suppressed relative to light-light transitions, explaining the empirical distribution obtained.

A similar argument can be used to explain the suppression of (13) and (23)  generation coefficients relative to (12) in the mixed ($\mathbf{8},\mathbf{8}$) representation. Since this representation is constructed as a product of octets from two flavour groups, the suppression of third generation transitions is greater than for the $\mathbf{8}$.  Explicitly, each component $C^{(8,8)}_{FG,i3i3}$ necessarily contains an (i3) octet entry from each flavour group. Given that both of these vanish when the spurions are coplanar, departures from this limit therefore introduce two small factors, whereas the corresponding octet coefficient only contains one.

The $\mathbf{27}$ contains different contractions, including products $(S_{aa})_{ii}(S_{bb})_{jj}^{*}=(\phi_a)_i^2(\phi_b)_j^{*2}$, as defined in in Appendix~\ref{app:smeft}.  These depend separately on the projections of the fundamentals onto the two mass directions and can therefore distinguish $(13)$ from $(23)$. An illustrative power counting makes this distinction explicit. For spurion magnitudes proportional to $1:\epsilon:\epsilon^2$, with generic orientations on both flavour sides, the leading SMEFT coefficients in the mass basis scale as
\begin{equation}
\begin{array}{c|ccc}
&(12)&(13)&(23) \\
\hline
|A_{ij}|&
\epsilon^2&\epsilon^4&\epsilon^4\\
|C^{(27)}_{ijij}|&
\epsilon^2&\epsilon^4&\epsilon^6\\
|C^{(8,8)}_{ijij}|&
\epsilon^4&\epsilon^8&\epsilon^8
\end{array}~.
\end{equation} This demonstrates the common parametric suppression of the $(13)$ and $(23)$ entries in the octet and mixed channels and the additional suppression of the  $(23)$ entry in the $\mathbf{27}$.

The enhancement of transitions between the light generations has direct phenomenological implications.
In the down-quark mass basis, the (1212) components of the same-chirality $\mathbf{27}$ tensors and mixed $(8,8)_{Qd}$ tensor generate local strangeness $\Delta S=2$ interactions of the form
\begin{equation}
\mathcal L_{\Delta S=2}\supset\frac1{\Lambda_F^2}
\left[
c_{LL}(\bar d_L\gamma_\mu s_L)^2
+c_{RR}(\bar d_R\gamma_\mu s_R)^2
+c_{LR}(\bar d_L\gamma_\mu s_L)
          (\bar d_R\gamma^\mu s_R)
\right]+\mathrm{h.c.}~.
\end{equation}
These operators contribute directly to  $K^0$--$\bar K^0$ mixing which is strongly constrained  by measurements of the neutral Kaon mass splitting $\Delta m_K$ and the indirect CP-violation parameter $\epsilon_K$ \cite{AebischerEtAl2020,UTfit2008}. In usual conventions, these observables primarily probe the real and imaginary parts respectively of the new physics mixing amplitude. Since complex spurions generically generate new CP violating phases, $\epsilon_K$ provides particularly strong sensitivity. Of the various operators, the mixed chirality (LR) operator is especially constrained.  Not only is its matrix element chirally enhanced, but QCD evolution further enhances its contribution relative to the same chirality (LL and RR) operators. To get a rough estimate of the flavour bound we assume that the colour indices are contracted within each current such that $c_{LR}$ corresponds to the coefficient of $O_{qd}^{(1)}{}_{1212}$. The published constraint on this operator at $\mu=1\,\mathrm{TeV}$ at the 95\% confidence level is \begin{equation}
    \frac{|\mathrm{Im}\,c_{LR}(1\,\mathrm{TeV})|}
         {\Lambda_F^2}
    \lesssim 6.3\times10^{-11}\,\mathrm{TeV}^{-2}
   ,
\end{equation} accounting for matching, running and hadronic matrix elements \cite{Silvestrini:2018dos}. This implies
\begin{equation}
    \Lambda_F \gtrsim
    1.3\times10^4\,\mathrm{TeV}
    \left(
    \frac{|\mathrm{Im}\,c_{LR}(1\,\mathrm{TeV})|}
         {10^{-2}}
    \right)^{1/2}.
\end{equation}
For coefficients of the typical magnitude found in our scan
and generic, unsuppressed CP phases, precision kaon measurements therefore probe flavour scales of order $10^4\,\mathrm{TeV}$. We emphasise that this is a single operator constraint and a full UV-scale bound should involve all generated coefficients. 

The corresponding up-sector transitions are probed by
$D^0$-$\bar D^0$ mixing, while transitions involving the third
generation enter $B_d$ and $B_s$ mixing. The enhancement of
light-generation transitions in the GIFT, together with the strong sensitivity of $\epsilon_K$, nevertheless renders precision kaon physics a leading probe of the model assuming generic CP phases.

\begin{figure}[t]
\begin{center}
\includegraphics[width=0.7\textwidth]{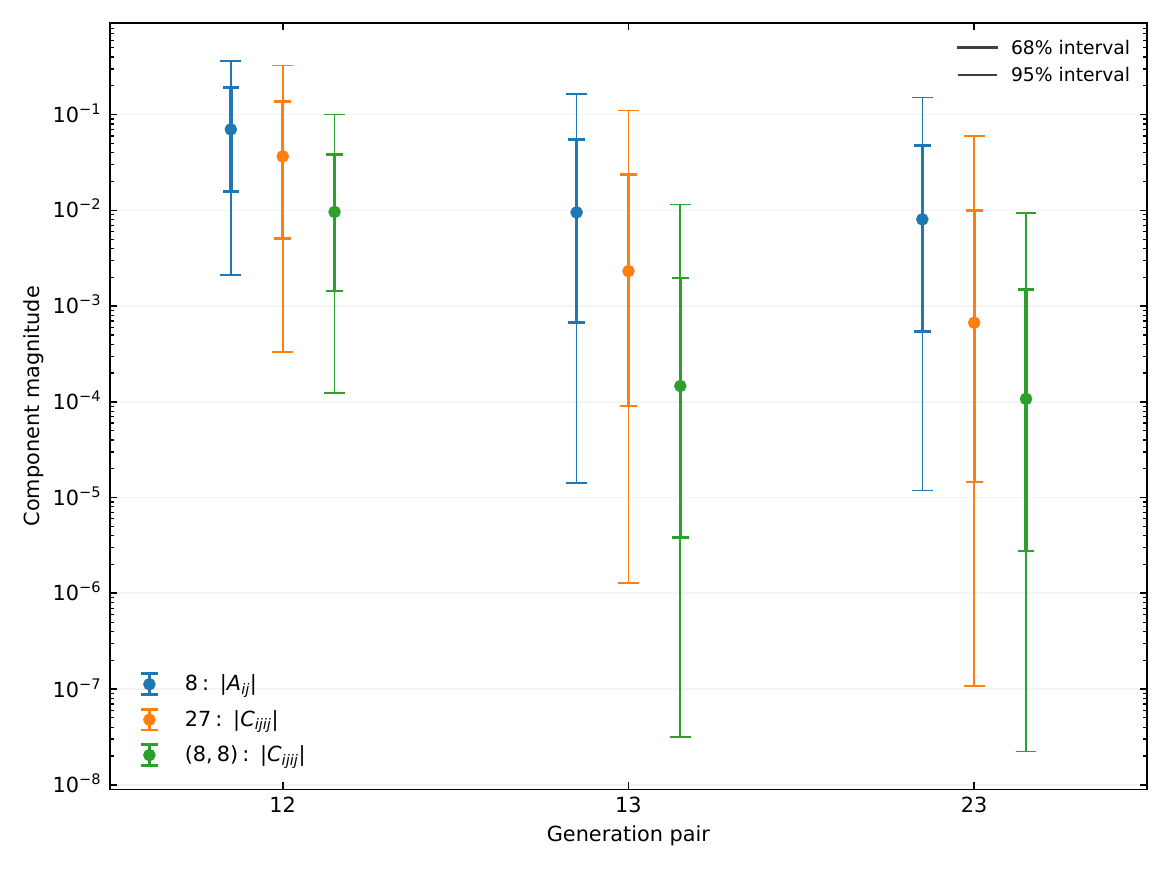} 
\caption{Magnitudes of flavour-changing mass-basis components in the $\mathbf{8}$, $\mathbf{27}$ and $(\mathbf{8},\mathbf{8})$ representations. The octet shows $|A_{ij}|$, while the other representations show $|C_{ijij}|$. Points denote medians and bars the empirical $68\%$ and $95\%$ intervals over $10^5$ randomly drawn configurations. One representative current assignment is shown for each flavour representation: $u_L$ for the $\mathbf{8}$ and $\mathbf{27}$, and $(u_L,u_R)$ for the ($\mathbf{8}$,$\mathbf{8}$). The other current assignments give near identical distributions.}
\label{fig:smeft}
\end{center}
\end{figure}

\section{UV Considerations}\label{sec:UV}
There are many possible origins of flavour symmetry breaking in the UV and it is not necessary to commit to any particular scenario in order for the explanatory power of the GIFT to remain.  Nonetheless, in this section we sketch the features of one possible class of UV-completions, but remind that this particular scenario is not obligatory.

\subsection{Potential}\label{sec:potential}
We now assess whether the generic flavour breaking patterns assumed in the above can arise dynamically from a renormalisable potential.\footnote{See \cite{AlonsoEtAl2011,EspinosaFongNardi2013} for studies of dynamical spontaneous flavour symmetry breaking.}  It is interesting to understand if one possible UV scenario is for the flavour symmetries to be gauged in the UV and Higgsed by some dynamical scalar fields, somewhat \`a la \cite{GrinsteinEtAl2010}.  In this way the picture would be analogous to the approximate $\text{SU}(2)_L$ global symmetry of the light fermions in the SM which appears well below the EW scale as a global symmetry explicitly broken by the spurion fermion masses which are, in the UV, arising through the spontaneous breaking of a gauge symmetry.  If an analogous narrative were possible this would add a further sense of plausibility to the model.

Consider $N$ scalar fields $\phi_i$ of mass $m_i$ transforming in the fundamental of $SU(3)$, each charged under an independent  $\mathcal{Z}_2^{(i)}$ symmetry. The most general  $SU(3)\times\mathcal{Z}_2^N$ invariant renormalisable potential is \begin{align}\label{eq:pot}
V_N ={}&
\sum_{i=1}^{N}
\left[
m_i^2\,\phi_i^\dagger\phi_i
+\lambda_i(\phi_i^\dagger\phi_i)^2
\right]
\nonumber\\
&+
\sum_{i<j}
\left[
\lambda_{ij}
(\phi_i^\dagger\phi_i)
(\phi_j^\dagger\phi_j)
+\kappa_{ij}
\left|\phi_i^\dagger\phi_j\right|^2
+\left\{
\rho_{ij}
(\phi_i^\dagger\phi_j)^2
+\mathrm{h.c.}
\right\}
\right]~,
\end{align}
where $\lambda_i$ is a real self-quartic coupling, $\lambda_{ij}$ and $\kappa_{ij}$ real pairwise quartic couplings and $\rho_{ij}$ is generically complex. Note that the potential as written here holds for a single flavour group as we assume the spurions for each group have an independent potential.  

The construction described in the previous section assumes a set of three linearly independent fundamental VEVs which completely break $SU(3)$. However, such a generic breaking pattern cannot arise as the isolated minimum of the above potential for $N = 3$. To see this, note that by exploiting an $SU(3)$ rotation, $\langle \phi_1 \rangle$ and $\langle \phi_2 \rangle$ can be chosen (without loss of generality) to span a plane. Writing the component of  $\langle \phi_3 \rangle$ orthogonal to this plane as $\propto \sin \theta$ it is straightforward to see that the projections of $\phi_3$ onto both $\phi_1$ and $\phi_2$ are then proportional to $\cos \theta$. Since the renormalisable potential depends on the relative orientations only through pairwise overlaps, it follows that the  $\theta$ dependence  of the potential is of the form $V_3 (\theta) = V_0 + K \cos^2 \theta$ which has isolated minima at $\theta = 0$ or $\theta = \pi/2$. In either situation, the vacua fail to realise the required generic flavour breaking.  For $\theta = 0$  the three VEVs lie in a plane resulting in collinear cross-products whereas for $\theta = \pi/2$ the  pairwise  overlaps of $\phi_3$ with  $\phi_1$ and $\phi_2$ vanish. In both cases the leading order Yukawa has rank $\leq 1$. 

This obstruction can be lifted by increasing the number of fundamental spurions to $N = 4$.\footnote{See \cite{FongNardi2014} for a similar discussion.} The enlarged set of alignment interactions then permit isolated vacua in which $SU(3)$ is completely broken and the first three VEVs are not coplanar.  Thus in order to generate the effectively random background values for the various $\phi$'s we appeal to at least four dynamical $\phi$ fields in the UV and imagine that the potential parameters are essentially random, thus giving rise to effectively random vacuum expectation values.

\subsection{UV-Completion}\label{sec:UV}
If the symmetry breaking were to arise as sketched above then to retain the Yukawa construction considered in the previous section it is necessary to prevent the fourth field from entering the Yukawa at leading order since the observed flavour parameters are not reproduced generically, as shown in Fig.\ \ref{fig:4spurions}. 

One way in which the simple dynamical scenario can work is if there is an additional UV selection rule which forbids $\phi_4$ from entering in the Yukawa operator. In this way, the fourth scalar would be interpreted as an alignment field, providing a means to dynamically realise the assumed flavour breaking underlying the 3+3 spurion construction detailed above, but not as an active participant in the generation of the Yukawas.\footnote{See \cite{EspinosaFongNardi2013} for a related motivation.}

To explain the absence of the fourth spurion from the Yukawa and from the leading order SMEFT operators it is possible that the effective Yukawa operators arise from integrating out heavy mediator fields. The dependence of the Yukawa operators on the flavour-breaking fundamental spurions is then determined by symmetries respected by the renormalisable couplings in the UV theory.  Broad classes of mediators require that they carry the $\mathcal{Z}_2$ charges in order to connect spurions and generate the Yukawa operator.  If none of the mediators are charged under the $\mathcal{Z}_2^{(4)}$ then a renormalizable mediator vertex involving a single $\phi_4$ is forbidden and consequently no leading-order chain generating the leading Yukawa will contain $\phi_4$.  In this way $\phi_4$ could be fully present in the scalar potential and responsible for the generic misalignment of the first three scalar VEVs, yet  not enter the leading order Yukawa itself.\footnote{Loops of $\phi$'s could bring $\phi_4$ pairs into the Yukawas, however these terms would be suppressed by at least one loop factor and also the mass scale associated with the spurion dynamics (radial modes) in the limit where they are heavy, since fixed backgrounds cannot generate operator mixing in the scalar potential.  As a result, there exist scenarios in which these corrections are parametrically small.}

Another important aspect in this respect concerns the flavour violating SMEFT operators of Sec.\ \ref{sec:flavpheno}.  The generic expectations were sketched there, however they could be heavily UV-dependent.  For instance, if the only connection between SM fermions and the $\phi$ spurions is through new fermions then it is possible that four-fermion SMEFT operators are generated at one-loop, with the Yukawas generated at tree-level.  Furthermore, the one-loop diagrams can contain many more spurion factors than required by IR symmetries alone.  As a result, the status of flavour-violating phenomenology depends significantly on the nature of the UV-completion.

\section{Conclusions}\label{sec:conclusions}
All cows are spherical if you stand far enough from them.  Stated more universally, due to the emergence of accidental symmetries, the deep IR can be more symmetric than the UV from which it emerges.  In this work we have shown this may also be the case for flavour.  It is possible that the hierarchies observed within the charged fermion sector are a consequence of the emergence of accidental SU$(2)$ symmetries in the IR, rather than being the consequence of fundamentally hierarchical flavour symmetry breaking in the UV.  Due to the different flavour representations of the charged fermion Dirac and neutrino Majorana mass operators, this possibility offers not only an explanation of hierarchies, but also an explanation of the observed differences between neutral and charged fermion sectors.

In particle theory we are drawn to unification, for a variety of scientific or even \ae sthetic reasons.  The GIFT presented here is in some broader sense a unification with respect to flavour symmetry breaking.  The flavour groups themselves are not unified, however the nature of flavour symmetry breaking is unified across all sectors, all generations and families being treated similarly.  All significant differences, be it amongst generations or between charged and neutral fermions, emerge in the IR.

We have opted for a statistical treatment, however that is only with a view towards parameterising our ignorance of the UV dynamics.  As a result, quantitative predictions should be taken with a pinch of salt.  We have assumed that all spurion vevs are uncorrelated, however that may not be the case in a given UV model.  Indeed, in the simple scenario of Sec.\ \ref{sec:potential} they are correlated.  Secondly we have assumed essentially a flat distribution for spurion vevs and directions, which also need not be the case.  The quantitative predictions, both in terms of central values and in terms of ranges are sensitive to this aspect and so both should be interpreted with some flexibility; the point being to show that an accommodating hierarchy plausibly emerges.  Finally we note that, on a log-plot, the predicted ranges can seem broad.  However in any model of this nature they will have to be broad to accommodate the breadth of values spanned by observed parameters.

A simple EFT perspective on the GIFT reveals the clear prediction that light family precision observables provide the strongest probes, elevating precision kaon physics to pole position.  For that same reason, for generic SMEFT coefficients with unsuppressed CP-phases precision kaon physics places strong constraints on the allowed flavour-breaking, leaving the flavour hierarchy problem regarding the separation of flavour and electroweak scales not only unresolved but, if anything, exacerbated.  We do not attempt to quantify a preference for a specific neutrino mass hierarchy, although emerging evidence for a normal hierarchy (see \cite{Esteban:2024eli,JUNO2026}) would suggest that the tension with PMNS element predictions shown in Fig.\ \ref{fig:nunormal} may be viewed critically.

In some sense the GIFT has commonalities with models of breaking by non-minimal spurions \cite{Banks:2025pxa,GreljoValenti2026}.  Indeed, as a result of the $\mathcal{Z}_2$ symmetries all symmetry-breaking operators can be constructed from combinations of sextet and octet spurions.  It should be kept in mind that in this case the sextet and octet values are correlated, being ultimately constructed from the same underlying fundamental spurions.   Furthermore, for the GIFT the planar vev limit enforces a rank-1 Yukawa matrix at all orders, distinct from the constructions of \cite{Banks:2025pxa,GreljoValenti2026}.

Finally, we comment on the nature of prediction in a GIFT versus more canonical scenarios.  Typically models invoke some structure that will accommodate hierarchies in a natural manner.  For instance, the U(1) charges in a FN model can be chosen such as to generate the observed hierarchies, however those charges aren't themselves predicted.  For a GIFT the model is in some sense more predictive, since all generations are treated equally in the UV and the hierarchy emerges in the IR from the result of small $\mathcal{O}(1)$ differences in the UV.  This is brought home most notably for the case of the PMNS matrix, where the mixing angles are inextricably, but non-trivially, linked to the charged lepton mass spectrum.  We raise this point not to argue that one or other class of model is better motivated, rather to highlight that the nature of the prediction is qualitatively different.

\section{Acknowledgements}
We thank Graeme Crawford, Admir Greljo, Dave Sutherland and Neal Weiner for helpful conversations. HB is supported by the James Arthur Postdoctoral Fellowship at New York University and is grateful to the CERN TH department for hospitality while part of this work was completed. We thank the IAS workshop `Model Building in 2030', where this work was partially initiated. We acknowledge the use of AI for generating code, affiliation labels, and as a putative referee.

\appendix

\section{Spurion Parameterisation}
\label{app:spurpar}
Due to the $SU(3)_F$ symmetry we may, without loss of generality, for each group and set of spurions, perform a remaining group transformation to bring the three spurions into the form
\begin{eqnarray}
\langle \phi_1 \rangle & = & v_1 (0,0,1) ~~,\\
\langle \phi_2 \rangle & = & v_2 \left(0,\sin \theta_2,e^{i \beta} \cos \theta_2  \right) ~~, \nonumber\\
\langle \phi_3 \rangle & = & v_3 \left(e^{i \delta_1} \sin \theta_3,e^{i \delta_2} \sin \alpha \cos \theta_3, e^{i \delta_3} \cos \alpha \cos \theta_3 \right) ~~. \nonumber\\
\end{eqnarray}
Spurion magnitudes $v_{1-3}$ are drawn from a flat distribution over $[0,1]$, $\beta$ and $\delta_{1-3}$ are drawn from a flat distribution over $[0,2 \pi]$.  To ensure that the vectors are drawn evenly over the sphere the remaining angles are populated by drawing from the flat random variables $u_{1-3}$ over $[0,1]$, and generated as $\alpha = \sin^{-1} \sqrt{u_1}$, $\theta_2 = \sin^{-1} u_2^{1/4}$, and $\theta_3 = \cos^{-1} (1-u_3)^{1/4}$.  All spurions are drawn independently and all Wilson coefficient elements are drawn from flat distributions over $[-1,1]$.  

\section{SMEFT tensor construction}
\label{app:smeft}
Suppressing powers of the normalisation scale required to make the coefficients dimensionless, the leading octet of a given flavour group can be constructed from the fundamental spurions according to 
\begin{equation}
A_F=\sum_a c_{Fa}\Delta_{Fa}.
\end{equation}
where 
\begin{equation}
\Delta_{Fa}
=\phi_{Fa}\phi_{Fa}^{\dagger}
-\frac{\phi_{Fa}^{\dagger}\phi_{Fa}}{3}\mathbf{1},
\end{equation}
and the $c$  are three independent real weights sampled uniformly on [-1,1]. Here $F = Q,u,d$ labels the flavour group and $a$ distinguishes the three fundamental scalar fields.  

The mixed tensors can be analogously built as 
\begin{equation}
C^{(8,8)}_{FG,ijkl}
=\sum_{a,b=1}^{3}
w_{FG,ab}
(\Delta_{Fa})_{ij}(\Delta_{Gb})_{kl}~,
\end{equation}
with 9 independent real weights $w$, which we once again sampled uniformly on [-1,1]. 

The $\mathbf{27}$ can be constructed from symmetric sextets
\begin{equation}
S_{F,aa}=\phi_{Fa}\phi_{Fa}^{T},
\qquad
S_{F,ab}
=\frac{\phi_{Fa}\phi_{Fb}^{T}+\phi_{Fb}\phi_{Fa}^{T}}{\sqrt2},
\quad a<b,
\end{equation} 
using that $\mathbf{6}\otimes\overline{\mathbf{6}}=\mathbf{1}\oplus\mathbf{8}\oplus\mathbf{27},$ and then removing the singlet and adjoint traces. Suppressing the flavour index on both tensors and coefficients, the leading Hermitian construction compatible with the independent $Z_2$ symmetries is 
\begin{align}
X={}&\sum_{a\leq b}\alpha_{ab}S_{ab}\otimes S_{ab}^{*}
\nonumber\\
&+\frac{1}{\sqrt{2}}\sum_{a<b}
\left[
(\rho_{ab}-i\sigma_{ab})S_{aa}\otimes S_{bb}^{*}
+(\rho_{ab}+i\sigma_{ab})S_{bb}\otimes S_{aa}^{*}
\right],
\label{eq:smeft-27-untraced}
\end{align}  where $(S\otimes T^{*})_{ijkl}=S_{ik}T_{jl}^{*}$. Defining
\begin{equation}
R_{ij}=\sum_m X_{ijmm},
\qquad
r=\sum_m R_{mm},
\end{equation}
the traceless tensor is then explicitly
\begin{align}
C^{(27)}_{ijkl}={}&X_{ijkl}
-\frac{1}{5}\left(
\delta_{ij}R_{kl}+\delta_{il}R_{kj}
+\delta_{kj}R_{il}+\delta_{kl}R_{ij}
\right)
\nonumber\\
&+\frac{r}{20}\left(
\delta_{ij}\delta_{kl}+\delta_{il}\delta_{kj}
\right).
\label{eq:smeft-27}
\end{align}
This construction involves 12 independent real weights: six $\alpha_{ab}$, three $\rho_{ab}$ and three $\sigma_{ab}$, each of which are selected randomly, sampling uniformly on $[-1,1]$.

\bibliographystyle{JHEP}
\bibliography{bib}

\end{document}